 \documentclass[final,5p,times,twocolumn]{elsarticle}

\usepackage{hyperref}
\usepackage{siunitx}
\usepackage{amssymb}
\usepackage{booktabs}
\usepackage{multirow}
\usepackage{lipsum}
\usepackage{adjustbox}
\usepackage{xspace}

\newcommand{\iso}[2]{\ensuremath{^{#1}}\ifmmode\text{#2}\else#2\fi}
\newcommand{\ex}{\ensuremath{E_{\text{x}}}\xspace}
\newcommand{\ctwos}{\ensuremath{\text{C}^2{\text{S}}}\xspace}
\newcommand{\jpi}{\ensuremath{J^{\pi}}\xspace}

\DeclareSIUnit{\bar}{bar}
\DeclareSIUnit{\amu}{u}
\DeclareSIUnit{\deuterons}{deuterons}
\DeclareSIUnit{\protons}{protons}

\journal{Physics Letters B}
\begin{document}

\begin{frontmatter}



\title{Low-lying spectroscopy of \texorpdfstring{\iso{19}{O}}{19O} and the neutron $p-sd$ gap in \texorpdfstring{\iso{20}{O}}{20O}}


\author[usc]{M. Lozano-González}
\ead{miguel.lozano.gonzalez@usc.es}
\author[usc]{B. Fernández-Domínguez}
\ead{beatriz.fernandez.dominguez@usc.es}
\author[usc]{J. Lois-Fuentes}
\author[ganil]{T. Roger}
\author[lpc]{F. Delaunay}
\author[usc]{I. Blanco-Calviño}
\author[ganil]{O. Sorlin}
\author[cns]{T. Otsuka}
\author[nat]{T. Suzuki\corref{currentSuzuki}}
\cortext[currentSuzuki]{
Present address: Department of Physics, College of Humanities and Sciences, Nihon University, Sakurajosui 3, Setagayaku, Tokyo 156-8550, Japan and School of Physics, Beihang University, 37 Xueyuan Road, Haidian District, Beijing 100191, People’s Republic of China}
\author[lpc]{N.L. Achouri}
\author[usc]{M. Caamaño}
\author[usc]{C. Cabo}
\author[ganil]{L. Caceres}
\author[kuleuven]{A. Candiello}
\author[npi,charles]{A. Cassisa}
\author[kuleuven]{A. Ceulemans}
\author[lp2ib]{Q. Delignac}
\author[huelva]{J.A. Dueñas}
\author[usc]{D. Fernández-Fernández}
\author[kuleuven]{S. Fracassetti}
\author[lp2ib]{J. Giovinazzo}
\author[lp2ib]{S. Grévy}
\author[regina]{G.F. Grinyer}
\author[usp]{V. Guimarães}
\author[ganil]{O. Kamalou}
\author[lp2ib,iem_csic]{T. Kurtukian-Nieto}
\author[kuleuven,obafemi]{M.B. Latif}
\author[ganil]{B. Mauss}
\author[ganil]{C. Nicolle}
\author[lp2ib]{A. Ortega-Moral}
\author[ganil]{J. Pancin}
\author[ganil]{J. Piot}
\author[kuleuven]{O. Poleshchuk}
\author[kuleuven]{R. Raabe}
\author[usc]{D. Ramos}
\author[usc]{D. Regueira-Castro}
\author[ub_fqa,unimi, infn_mi,ub_icc]{X. Roca-Maza}
\author[huelva]{A.M. Sánchez-Benítez}
\author[ganil]{J.-C. Thomas}
\author[irfu]{M. Vandebrouck}
\author[usp]{J.C. Zamora}

\affiliation[usc]{organization={IGFAE and Dpt. de Física de Partículas, Universidade de Santiago de Compostela},
            addressline={E-15758},
            city={Santiago de Compostela},
            country={Spain}}

\affiliation[ganil]{organization={GANIL, CEA/DRF-CNRS/IN2P3},
            addressline={Bd. Henri Becquerel, BP 55027},
            city={Caen},
            postcode={F-14076},
            country={France}}

\affiliation[lpc]{organization={LPC Caen UMR6534, Université de Caen Normandie, ENSICAEN, CNRS/IN2P3},
            city={Caen},
            postcode={F-14000},
            country={France}}

\affiliation[cns]{organization={CNS, University of Tokyo},
            addressline={7-3-1 Hongo, Bunkyo-ku},
            city={Tokyo},
            country={Japan}}

\affiliation[nat]{organization={NAT Research Center, NAT Corporation},
            addressline={3129-45 Hibara, Muramatsu, Tokai, Naka},
            postcode={319-1112},
            country={Ibaraki, Japan}}

            
\affiliation[kuleuven]{organization={KU Leuven, Instituut voor Kern- en Stralingsfysica},
            addressline={Celestijnenlaan 200d},
            city={Leuven},
            postcode={3001},
            country={Belgium}}

\affiliation[npi]{organization={Nuclear Physics Institute of the Czech Academy of Sciences},
            addressline={Husinec-Řež CZ-25068 No. 130},
            country={Czech Republic}}

\affiliation[charles]{organization={Charles University, Faculty of Mathematics and Physics},
            addressline={Ke Karlovu 3},
            city={Praha 2},
            postcode={121 16},
            country={Czech Republic}}

\affiliation[lp2ib]{organization={Laboratoire de Physique des deux Infinis Bordeaux (LP2IB), UMR 5797, CNRS/IN2P3, Université de Bordeaux},
            addressline={Chemin du Solarium},
            city={Gradignan},
            postcode={F-33170},
            country={France}}

\affiliation[huelva]{organization={Departamento de Ingeniería Eléctrica y Centro de Estudios Avanzados en Física, Matemáticas y Computación, Universidad de Huelva},
            city={Huelva},
            postcode={21071},
            country={Spain}}

\affiliation[regina]{organization={Department of Physics, University of Regina},
            city={Regina},
            postcode={SK S4S 0A2},
            country={Canada}}

\affiliation[usp]{organization={Departamento de Física Nuclear, Instituto de Física da Universidade de São Paulo},
            addressline={CP 66318},
            city={São Paulo},
            postcode={05315-970},
            state={SP},
            country={Brazil}}

\affiliation[irfu]{organization={Université Paris-Saclay, CEA, IRFU},
            postcode={91191},
            city={Gif-sur-Yvette},
            country={France}}
            
\affiliation[ub_fqa]{organization={Departament de Física Quàntica i Astrofísica, Universitat de Barcelona},
            addressline={Martí i Franquès, 1},
            postcode={08028},
            city={Barcelona},
            country={Spain}}

\affiliation[unimi]{organization={Dipartimento di Fisica "Aldo Pontremoli", Università degli Studi di Milano},
            postcode={20133},
            city={Milano},
            country={Italy}}

\affiliation[infn_mi]{organization={INFN, Sezione di Milano},
            postcode={20133},
            city={Milano},
            country={Italy}}

\affiliation[ub_icc]{organization={Institut de Ciències del Cosmos, Universitat de Barcelona},
            addressline={Martí i Franquès, 1},
            postcode={08028},
            city={Barcelona},
            country={Spain}}
\affiliation[iem_csic]{organization={Instituto de Estructura de la Materia, CSIC},
            addressline={c/Serano 212},
            postcode={28006},
            city={Madrid},
            country={Spain}}

\affiliation[obafemi]{organization={Division of Applied Nuclear Science and Technology, Centre for Energy Research and Development, Obafemi Awolowo University},
            postcode={220005},
            city={Ile-Ife},
            country={Nigeria}}

\begin{abstract}
The one-neutron removal transfer reaction \iso{20}{O}(d,t)\iso{19}{O} has been performed to study spectroscopy of \iso{19}{O} and to reconstruct effective single-particle energies (ESPEs) in \iso{20}{O}. Eleven states were populated in \iso{19}{O}: two carry significant $sd$-shell strength, and the remaining ones are neutron $0p$-hole states. The total strengths of the $\nu1s_{1/2}$, $\nu0d_{5/2}$ and $\nu0p_{1/2}$ orbitals were located, while only \qty{26(3)}{\percent} of the $\nu0p_{3/2}$ strength was measured. This enabled reconstruction of ESPEs and determination of the $\text{N} = 14$ (\qty{2.8(2)}{\MeV}) and $\text{N} = 8$ (\qty{8.3(5)}{\MeV}) gaps, and a lower limit of the $\text{N} = 6$ (\qty{2.8(6)}{\MeV}) gap, in \iso{20}{O}. To better reproduce our experimental results, shell-model calculations performed with the state-of-the-art SFO-tls interaction required more attractive (by \qty{-0.125}{\MeV}) $p-sd$ neutron-neutron monopole matrix elements, producing a \qty{2.25}{\MeV} smaller $\textrm{N} = 8$ shell closure for oxygen isotopes.
\end{abstract}




\end{frontmatter}




\section{Introduction}
\label{introduction}
Nuclear shell structure is known to evolve towards the drip lines, concentrating major efforts of modern nuclear physics research. Characterised by large energy gaps between single-particle levels, advances in radioactive-beam production have enabled the study of shell closures (magic numbers) under extreme isospin asymmetry, revealing the erosion of traditional magic numbers and the emergence of new ones \cite{sorlin2008}. Particularly interesting are neutron-rich exotic nuclei, for which a vast body of experimental data has enabled systematic studies across entire isotopic chains and has fostered the development of advanced shell-model interactions to understand their properties.

In this regard, neutron-rich oxygen isotopes provide a unique test bench of nucleon-nucleon (NN) interactions governing shell evolution. Across a modest range of neutron numbers, two new sub-shell closures at $\text{N} = 14$ and $\text{N} = 16$ have been unveiled, with \iso{22}{O} and \iso{24}{O} being two doubly magic nuclei \cite{ozawa2000,stanoiu2004,becheva2006,elekes2007,hoffman2009,hoffman2012,fernandez-dominguez2011,tshoo2012,tshoo2014}. The role of proton-neutron monopole interactions is highlighted, for instance, by two examples: the absence of the $\text{N}=14$ closure in carbon isotopes \cite{stanoiu2008, pereira-lopez2020}, and the shift of the neutron drip line from \iso{24}{O} to \iso{31}{F} ($\text{N} = 22$) \cite{sakurai1999}. Theoretical developments attribute the evolution of gaps, determined by effective single-particle energy (ESPE) differences, to the combined action of central, tensor, and two-body spin-orbit components of the monopole NN force \cite{otsuka2020}. The tensor part produces the largest deviations from ESPEs in the valley of stability; for example, the reduction of attractive tensor interaction between $\pi0p_{1/2}$ and $\nu0d_{5/2}$ orbitals as the proton orbital empties causes $\text{N} = 14$ not to be a magic number in carbon isotopes.

Contrary to proton-neutron (\textit{pn}) interactions, which can occur in either the isospin $T=0$ or $T=1$ channels, proton-proton (\textit{pp}) and neutron-neutron (\textit{nn}) interactions occur only in the symmetric $T=1$ configuration, which weakens their effects. However, $pp$ and $nn$ interactions are responsible for particular cases of shell evolution. For instance, the strong attractive $\nu0d_{5/2}-\nu0d_{5/2}$ interaction produces the $\text{N} = 14$ gap in \iso{22}{O} \cite{sorlin2008}. The knowledge of $nn$ interactions far from stability remains scarce. Therefore, constraining the $nn$-monopole two-body elements is essential to strengthen the predictive power of shell-model calculations and gain a deeper understanding of shell evolution.

This work uses \iso{20}{O} neutron ESPEs reconstructed by measuring the populated states in the one-neutron removal transfer reaction \iso{20}{O}(d,t)\iso{19}{O} to benchmark the state-of-the-art SFO-tls \cite{suzuki2003, suzuki2008} interaction. Specifically, ESPEs of $0p, 0d\;\text{and}\; 1s$ orbitals and $\text{N} = \qtylist{6;8;14}{}$ gaps are measured to assess neutron interactions between the $p-sd$ shells. From the comparison with the experimental data, we will determine whether modifications of the SFO-tls monopole terms are necessary to reproduce the experimental results. Our direct measurement of the $\textrm{N} = 8$ gap will confirm previous observations \cite{wiedeking2005} of a reduced gap in \iso{20}{O}.

The experiment employed the active target ACTAR TPC \cite{roger2018,mauss2019,giovinazzo2020}  to measure one-nucleon transfer reactions using an \iso{20}{O} beam on a deuterium target. Additional results from this experimental campaign have been published in \cite{loisfuentes2026}, demonstrating the capabilities of active-target devices in providing valuable inputs for both proton and neutron shell-evolution studies in a single setup.

\section{Experiment}
\subsection{Setup}
\begin{figure}[!htb]
    \centering
    \includegraphics[width=0.8\linewidth]{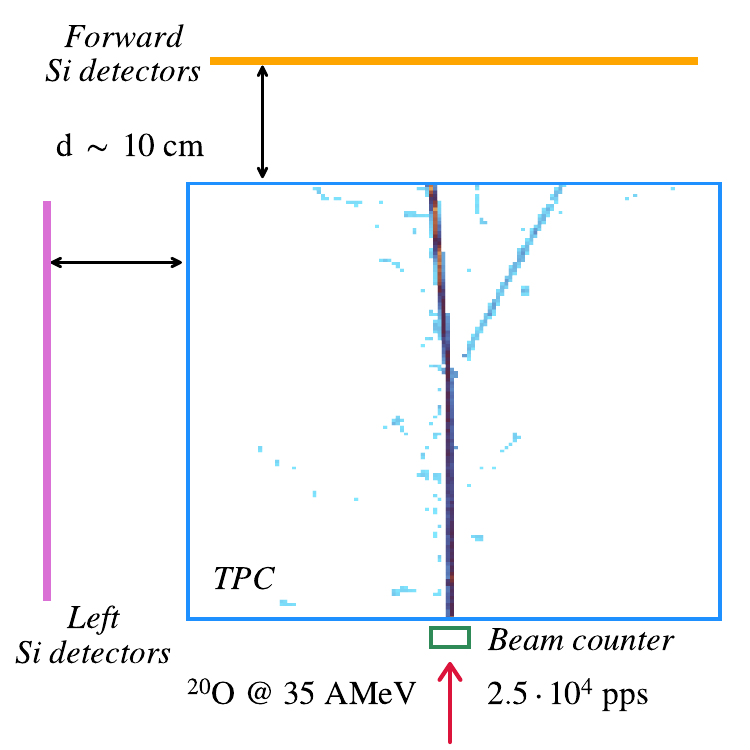}
    \caption{Layout of the experimental setup. The pad-plane projection of a real event is also shown. Si detector walls are schematically drawn on the corresponding placements around the TPC.}
    \label{fig:setup}
\end{figure}
A radioactive beam of \iso{20}{O} at \qty[parse-numbers=false]{35\textrm{A}}{\MeV} was delivered by the LISE \cite{anne1987} spectrometer of GANIL after fragmentation of a \qty[parse-numbers=false]{55\textrm{A}}{\MeV} \iso{22}{Ne} primary beam. With a purity close to \qty{100}{\percent} and an intensity of \qty{2.5e4}{pps}, the beam was directed into the active target ACTAR TPC filled with a \qty{90}{\percent} D$_2$ and \qty{10}{\percent} iC$_4$H$_{10}$ gas mixture at \qty{952}{\milli bar}. Such a setup, illustrated in \autoref{fig:setup}, enables the use of thick gaseous targets without resolution loss, achieving an equivalent CD$_2$ target thickness (\qty{10}{\milli\g\per\cm\squared}) five times larger than that of typical solid-target experiments. Two silicon detector walls were placed surrounding the active area to detect the light particles escaping the drift region, each comprising a different number of Si detectors with an active area of \qtyproduct[product-units=bracket-power]{8 x 5}{\cm} and \qty{500}{\micro\m} thickness. Eleven units formed a forward-facing layer to cover transfer reactions, while eight units were placed on one left-side layer to access elastic and inelastic channels. The detectors were placed \qty{10}{\cm} from the active area to minimise disturbance to the drift electric field. Additionally, a multiwire proportional counter was placed upstream of ACTAR TPC to count the number of incoming particles, allowing a computation of absolute reaction cross sections.

\subsection{Data analysis}
\begin{figure}[!htb]
    \centering
    \includegraphics[width=1\linewidth]{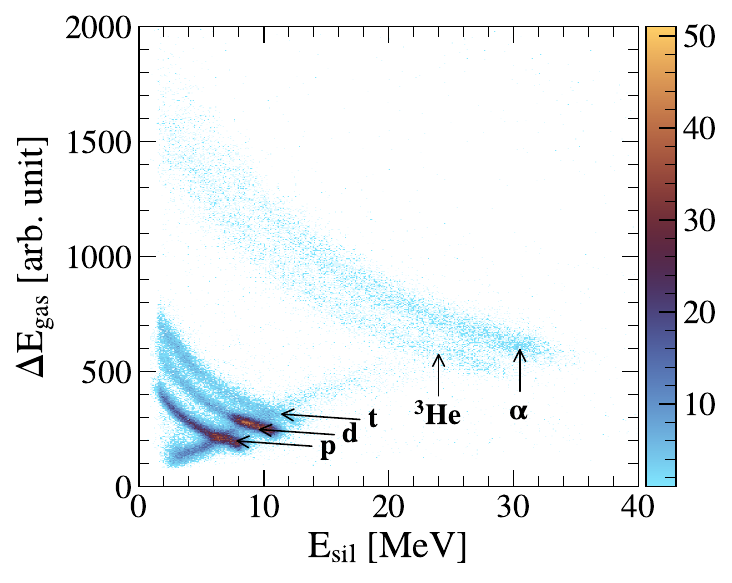} 
    \caption{PID of particles reaching the front Si wall, showing unambiguous separation between $Z=1$ and $Z=2$ isotopes.}
    \label{fig:pid}
\end{figure}

A specific analysis program developed for ACTAR TPC and tailored for reconstructing binary reactions under high-background conditions \cite{loisfuentes2026,actroot} was used to perform the data analysis. Within this framework, both the reaction vertex and the angle of the outgoing light ejectile can be reconstructed using the TPC information alone, reaching an overall \qty{95}{\percent} reconstruction efficiency for forward transfer-reaction events (and \qty{100}{\percent} for the (in)elastic case). The particle identification (PID) is obtained by plotting the energy loss in the gas averaged over the track length ($\Delta E_{\text{gas}}$) against the residual energy in the silicon detector ($E_{\text{sil}}$), as shown in \autoref{fig:pid}. Having identified the light particle, its energy at the vertex position is obtained by interpolating SRIM tables \cite{ziegler2010} starting from $E_{\text{sil}}$ across the track length. Combining this information with the laboratory angle and knowing the beam energy, the missing-mass technique is used to reconstruct the excitation energy (\ex) of the heavy fragment.

\section{Results}
\subsection{Excitation-energy spectrum and angular distributions}
\begin{figure*}[!htb]
    \centering
    \includegraphics[width=0.9\linewidth]{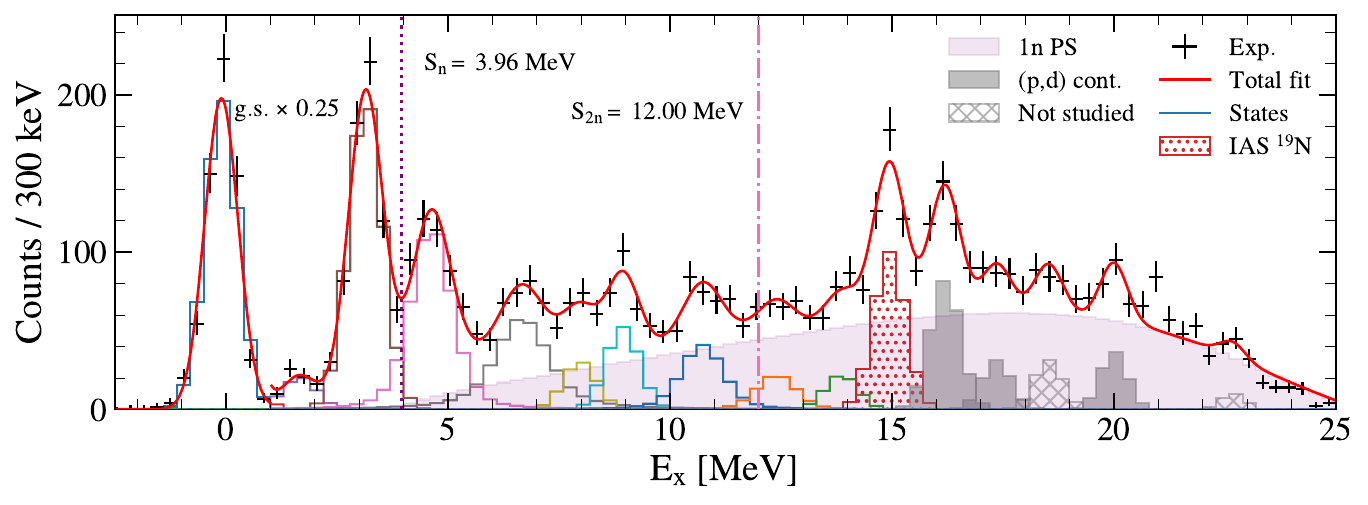}
    \caption{Excitation energy spectrum of \iso{19}{O} reconstructed by the missing-mass technique. While the global fit is shown with a solid red line, individual states are plotted as coloured solid histograms. Filled (both solid and hashed) histograms correspond to additional contributions, such as the one-neutron phase space or (p,d) contamination. A dot-filled peak highlights the IAS of \iso{19}{N}. Vertical dashed and dot-dashed lines represent the one-neutron and two-neutron separation energies, respectively.}
    \label{fig:ex}
\end{figure*}
\autoref{fig:ex} shows the excitation energy spectrum for the $\iso{20}{O}(\iso{}{d},\iso{}{t})\iso{19}{O}$ reaction, with a typical resolution of \qty{0.89}{\MeV} FWHM for the ground state, dominated by angular straggling of tritons in the gas. Bound states were fitted with Gaussian shapes, whereas a Voigt function (a Breit-Wigner convoluted with the experimental resolution) was employed for unbound ones, with the experimental resolution dominating their widths in all cases. In addition, contributions from three-body final states were included in the fit to model the background in the unbound region; however, only the one-neutron phase space ($\iso{}{t} + \iso{18}{O} + \iso{}{n}$) provided a non-negligible contribution. Furthermore, three peaks starting at \qty{16.2}{\MeV} were identified as arising from \iso{20}{O}(p,d) contamination in the triton PID at high energies. To avoid any bias, this region of the spectrum, which also includes two unidentified peaks, was not studied in the present publication.

Below the one-neutron separation energy ($S_{\text{n}} = \qty{3.96}{\MeV}$ \cite{kondev2021}), in addition to the ground state, two excited states are populated at \qtylist[list-pair-separator={ and }]{1.76(8);3.25(2)}{\MeV}, while eight structures are observed up to \qty{15}{\MeV}, well above the two-neutron emission threshold ($S_{\text{2n}} = \qty{12}{\MeV}$) at $\ex =$ \qtylist{4.73(5);6.77(9);8.1(1);9.04(7);10.8(1);12.5(2);14.0(1);15.04(4)}{\MeV}. This last state is the isobaric analogue state (IAS) of \iso{19}{N} ground state, which belongs to a $T = 5/2$ multiplet of states. Nuclear-energy differences between \iso{19}{O} and \iso{19}{N} evaluated using \cite{kondev2021} place it at $\ex = \qty{15.4}{\MeV}$, compatible with the observed value.
\begin{figure}[!htb]
    \centering
    \includegraphics[width=1\linewidth]{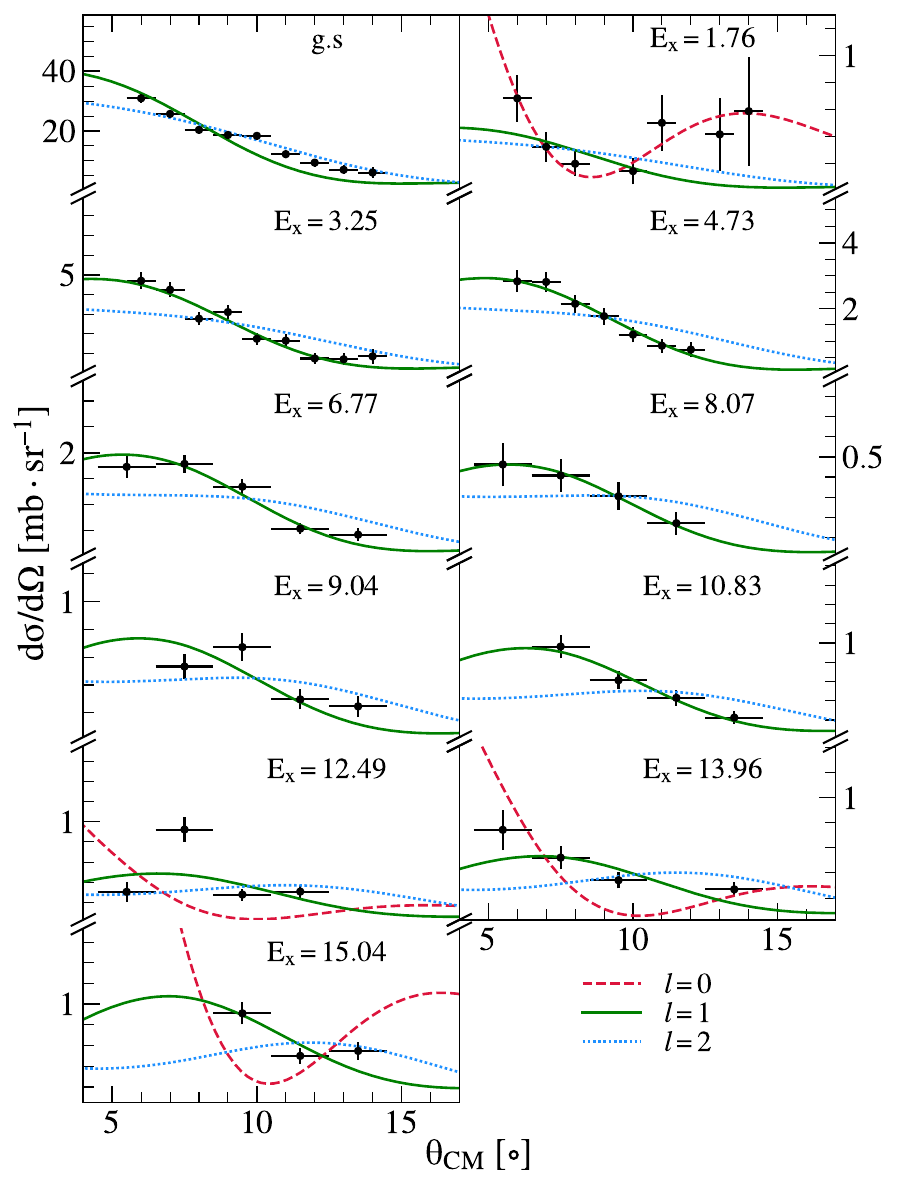}
    \caption{Angular distributions for the measured states compared to DWBA calculations assuming different $l$ values according to the legend. States are labelled by their \ex position, in \unit{MeV} units.}
    \label{fig:ang}
\end{figure}

The experimental angular distributions were obtained in the $[\num{5}, \num{15}]\unit{\degree}\; \theta_{\text{CM}}$ range and were compared with finite-range Distorted-Wave Born Approximation (DWBA) calculations computed with the \textsc{fresco} \cite{thompson1988} code. Optical model potentials (OMPs) modelling the incoming ($\iso{20}{O} + \iso{}{d}$) and outgoing ($\iso{19}{O} + \iso{}{t}$) channels were taken from the global parametrizations of Daehnick \cite{daehnick1980} and Pang \cite{pang2009}, respectively. The effect of the OMP choice on the spectroscopic factors was estimated to be \qty{11}{\percent} after comparing with the parameter sets of Haixia \cite{an2006}, DA1p \cite{zhang2016}, and HT1p \cite{pang2015}. The light-particle overlap $\langle \iso{}{t}\vert\text{d}\rangle$ was represented by GFMC ab-initio results \cite{brida2011}, while the heavy-particle overlaps $\langle \iso{20}{O}\vert\iso{19}{O}\rangle$ were modelled by single-particle wave functions generated in a Woods-Saxon potential whose depth was adjusted to represent the effective neutron separation energy using standard geometry ($r_0 = \qty{1.25}{\femto\m}$ and $a = \qty{0.65}{\femto\m}$) and including a fixed spin-orbit term ($V_{\text{so}} = \qty{6}{\MeV}$, $r_{\text{so}} = \qty{1.1}{\femto\m}$ and $a_{\text{so}}=a$). The impact of the $r_0$ choice on the spectroscopic factors was estimated after a sensitivity study employing realistic neutron radii from Skyrme calculations in the Hartree-Fock framework \cite{hai2024}. Such calculations suggest a valence-neutron radius $r_0 = \qty{1.28}{\femto\m}$ for \iso{20}{O} or an average \qty{1.33}{\femto\m} for nuclei with $Z$ in the \qtyrange{10}{20}{} range, yielding an average \qty{13}{\percent} systematic uncertainty in the spectroscopic factors. \autoref{fig:ang} compares the experimental angular distributions with the theoretical calculations assuming different $l$ transfers.

\subsection{Spectroscopic analysis aided by the shell model}
The angular-distribution shapes provide information about the orbital angular momentum ($l$) of the removed nucleon. In contrast, the normalisation factor between the experimental and calculated data (a free parameter in a $\chi^2$ minimisation) yields the spectroscopic factor (\ctwos), which is related to orbital occupancies in the parent \iso{20}{O} through sum rules \cite{macfarlane1960}. \autoref{tab:ex_ctwos} lists the \ctwos arising from the corresponding $l$ transfers shown in \autoref{fig:ang}.

Starting with the ground state, its angular distribution is well reproduced by an $l = 2$ transfer, in agreement with the $5/2^+$ assignment from previous studies \cite{ensdf} and with the independent-particle shell-model picture for 12 neutrons. The first excited state shows a distinctive $l=0$ shape, indicating a non-negligible occupation of the $1s_{1/2}$ orbital in the \iso{20}{O} ground-state wave function. Their combined occupancies of \qty{95.1(14)}{\percent} for $0d_{5/2}$ and \qty{4.9(14)}{\percent} for $1s_{1/2}$ orbits determine the effect of proton-neutron interactions in modifying the $\text{Z}=6$ spin-orbit gap, which was already investigated via the \iso{20}{O}(d,\iso{3}{He})\iso{19}{N} channel in this experiment \cite{loisfuentes2026}. The remaining states are well described by $l=1$ transfers, corresponding to neutron removals from the more bound $0p_{1/2}$ and $0p_{3/2}$ orbitals. To establish their $J$-values, a comparison with the shell model is necessary.

\begin{figure}[!htb]
    \centering
    \includegraphics[width=1\linewidth]{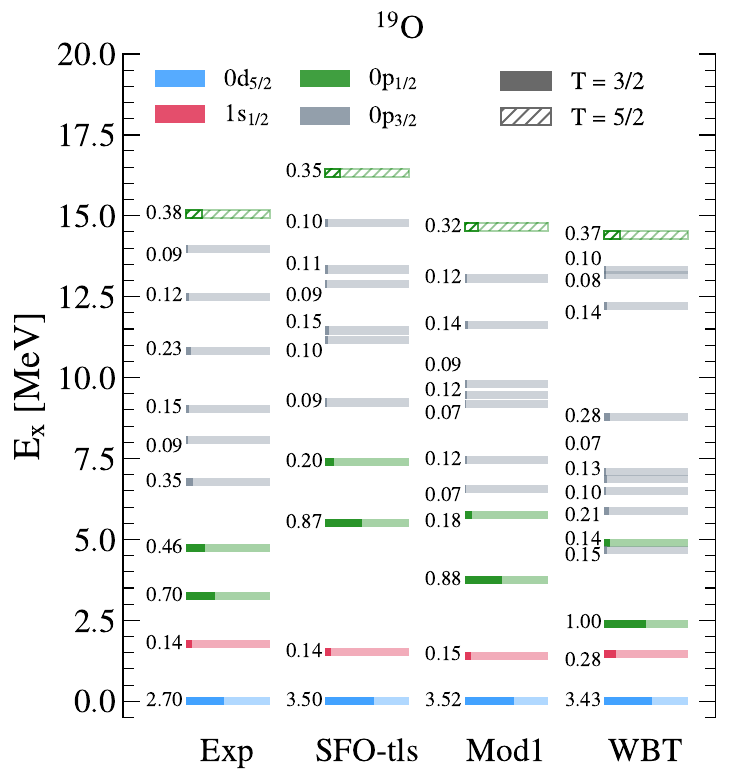}
    \caption{Comparison of experimental and theoretical energy levels. The $nlj$ (colours) and isospin (filling style) of the removed nucleon are indicated. Bar widths represent the corresponding occupancy fraction. For better visualisation, only theoretical states with $\ctwos \geq \qty{0.07}{}$ are represented. Predictions with the WBT interaction are also shown in the right column.}
    \label{fig:vertical}
\end{figure}

Shell-model calculations were therefore performed to help assign spin-parities for the $l = 1$ states and to interpret the experimental results, with the results shown in \autoref{fig:vertical}. As discussed in the introduction, the SFO-tls Hamiltonian \cite{suzuki2003, suzuki2008} was used as a reference. This interaction nicely reproduces the distribution of $p-sd$ states across neutron-rich carbon isotopes and is expected to perform well in the nearby oxygen chain. However, a modification of this interaction, Mod1 hereafter, was also used to assess the impact of tweaked two-body monopole matrix elements (TBMEs) in the reproduction of experimental observables. In this case, $nn$ and $pp$ monopoles between the $p-sd$ and $sd-sd$ shells were made more attractive by \qty{-0.125}{\MeV}, while for $pn$ interactions they were changed by \qty{-0.25}{\MeV}. Assuming a core of \iso{4}{He} in the calculations, a direct consequence of these TBME modifications is a \qty{2.25}{\MeV} reduction in the $\textrm{N} = 8$ gap for oxygen isotopes, as $sd$ orbitals are now more bound. In addition, a calculation in the $spsdpf$ space with the WBT interaction \cite{warburton1992, brown_private} was considered for further comparison.

According to the ordering presented in \autoref{fig:vertical}, the first two $0p$ states correspond to neutron removals from the $0p_{1/2}$ orbital, yielding  $1/2^-$ assignments, as with the isobaric analogue state of \iso{19}{N} at \qty{15.04(4)}{\MeV}. The remaining $0p$ levels instead correspond to neutron removals from the more bound $0p_{3/2}$ orbit, leading to $3/2^-$ final states. The $0p_{3/2}$ strength is severely fragmented across many states, preventing direct correspondence between measured and calculated $3/2^-$ levels. The Mod1 interaction lowers the $0p$ states by \qtyrange{1.5}{2}{\MeV} owing to the reduced $\textrm{N} = 8$ closure, thereby improving agreement with the experimental state positions. The WBT interaction yields a poorer description of $l = 1$ states, especially the energies of the two low-lying $1/2^-$ levels, which produce an $\textrm{N} = 8$ gap that is too small. Consequently, the subsequent discussion uses the Mod1 model as the reference and focuses on its comparison with the unmodified SFO-tls model.

\autoref{tab:ex_ctwos} compares the experimental spectroscopic factors with those obtained from Mod1 calculation. The \ctwos of the ground state is reduced by a factor of \qty{0.8(1)}{} with respect to the shell-model calculation, which agrees within the uncertainty with the reduction factor $\text{R}_s = \qty{0.6(1)}{}$ accounting for nucleon-nucleon correlations, as determined in $(e,e'p)$ experiments \cite{kramer2001} and validated in transfer measurements \cite{schiffer2012}. Similar arguments apply to the $1/2^+$ state. For the two low-lying $1/2^-$ states, the experiment finds a more even distribution of the strength than the shell-model results, while the \iso{19}{N} IAS is well reproduced by the shell model. The $3/2^-$ strength is severely fragmented across numerous levels in both experiment and theory, so the following comparison in terms of the summed strength is more meaningful.
\begin{table}[!htb]
\centering
\begin{adjustbox}{max width=\linewidth}
\begin{tabular}{@{}ccccccc@{}}
\toprule
\multicolumn{4}{c}{Experiment} & \multicolumn{3}{c}{Mod1 SFO-tls} \\
\cmidrule(lr){1-4}
\cmidrule(lr){5-7}
{\ex{} / \unit{\MeV}} & {\jpi} & {\ctwos} & {{$\vert$ANC$\vert$} / \unit{\femto\m^{-1/2}}}& {\ex{} / \unit{\MeV}} & {\jpi} & {\ctwos} \\ \midrule
0.000(7) & $5/2^{+}$ & 2.7(5) & \multicolumn{1}{c|}{3.6(3)} & 0 & $5/2^+$ & 3.52 \\
1.76(8) & $1/2^{+}$ & 0.14(3) & \multicolumn{1}{c|}{3.4(4)} & 1.41 & $1/2^+$ & 0.15 \\
3.25(2) & $1/2^{-}$ & 0.7(1) & \multicolumn{1}{c|}{4.6(4)} & 3.74 & $1/2^-$ & 0.88 \\
4.73(5) & $1/2^{-}$ & 0.46(8) & \multicolumn{1}{c|}{4.5(4)} & 5.75 & $1/2^-$ & 0.18 \\ \midrule
6.77(9) & $3/2^{-}$ & 0.35(6) & \multicolumn{1}{c|}{4.8(4)} & 6.55 & $3/2^-$ & 0.07 \\
8.1(1) & $3/2^{-}$ & 0.09(2) & \multicolumn{1}{c|}{2.8(3)} & 7.45 & $3/2^-$ & 0.12 \\
9.04(7) & $3/2^{-}$ & 0.15(3) & \multicolumn{1}{c|}{4.0(4)}& 9.18 & $3/2^-$ & 0.07 \\
10.8(1) & $3/2^{-}$ & 0.23(4) & \multicolumn{1}{c|}{5.6(5)} & 9.47 & $3/2^-$ & 0.12 \\
12.5(2) & $3/2^{-}$ & 0.12(3) & \multicolumn{1}{c|}{4.7(6)} & 9.80 & $3/2^-$ & 0.09 \\
14.0(1) & $3/2^{-}$ & 0.09(4) & \multicolumn{1}{c|}{4.5(12)} & 11.62 & $3/2^-$ & 0.14  \\
 &  & & \multicolumn{1}{c|}{} & 13.06 & $3/2^-$ & 0.12 \\
 \midrule
15.04(4) & $1/2^{-}$ & 0.38(8) & \multicolumn{1}{c|}{10.3(10)} & 14.66 & $1/2^-$ & 0.32 \\ \bottomrule
\end{tabular}
\end{adjustbox}
\caption{Experimental spectroscopic results of the \iso{20}{O}(d,t)\iso{19}{O} reaction, compared to Mod1 SFO-tls results. Values within the central block correspond to $3/2^-$ states, for which a direct identification with theoretical results could not be achieved. The last row corresponds to the IAS of \iso{19}{N}, with $T = 5/2$. }
\label{tab:ex_ctwos}
\end{table}

The values in the table\footnote{Besides states listed in \autoref{tab:ex_ctwos}, states carrying small pieces of strength were considered in the sum of theoretical results. The threshold was imposed by the experimental $\ctwos \geq \qty{0.04}{}$ limit.} provide a summed measured strength of \qty{2.7(5)}{} [\qty{3.52}{}], \qty{0.14(3)}{} [\qty{0.15}{}], \qty{1.5(2)}{} [\qty{1.49}{}], and \qty{1.0(1)}{} [\qty{0.91}{}] for the $0d_{5/2}$, $1s_{1/2}$, $0p_{1/2}$, and $0p_{3/2}$ orbitals, respectively, for the experimental [Mod1 SFO-tls] states. Relative to the maximum occupancy of the independent-particle shell model\footnote{In \iso{20}{O}, four neutrons occupy the $0d1s$ shell, and thus the maximum occupancy corresponds to $\text{minimum}(4, 2j+1)$.}, the present experiment exhausted \qty{68(12)}{\percent} [\qty{88}{\percent}], \qty{7(2)}{\percent} [\qty{8}{\percent}], \qty{77(8)}{\percent} [\qty{75}{\percent}], and \qty{26(3)}{} [\qty{23}{\percent}] of the respective orbital occupancies. While the $0p_{1/2}$ strength is nearly fully measured in the present experiment, only \qty{26}{\percent} of the $0p_{3/2}$ orbital is accessed; the remaining should appear at excitation energies higher than our experimental coverage.

\subsection{ESPEs and energy gaps}
\begin{figure}[!htb]
    \centering
    \includegraphics[width=1\linewidth]{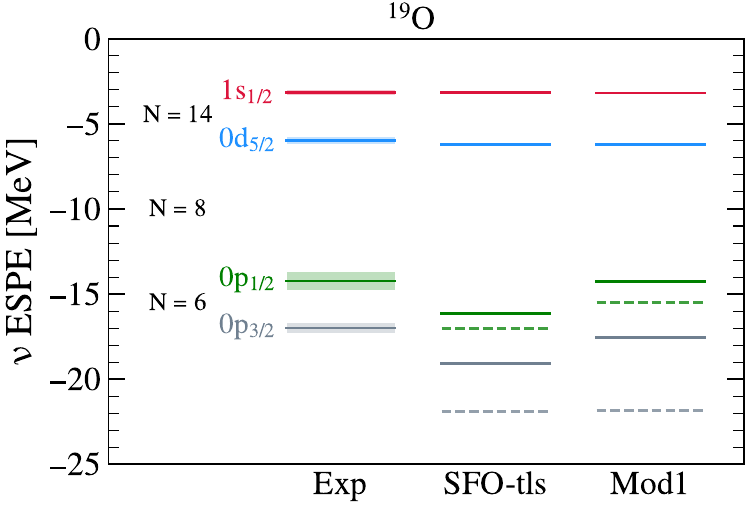}
    \caption{Neutron ESPEs of each accessed neutron orbital for the experimental (left column) and two theoretical SFO-tls models (centre and right). Shaded bands represent the experimental uncertainties. Dashed lines illustrate the effect of missing strength for $0p$ orbitals according to the calculations.}
    \label{fig:espes}
\end{figure}

Effective single-particle energies (ESPEs) were evaluated using the Baranger formula \cite{baranger1970}, and the results are plotted in \autoref{fig:espes} and listed in \autoref{tab:espes_gaps}. For the $0d_{5/2}$ and $1s_{1/2}$ orbitals, our measured strength was combined with the vacancy strength obtained in the one-neutron stripping \iso{20}{O}(d,p)\iso{21}{O} experiment of \cite{fernandez-dominguez2011}, which reported a $5/2^+$ ground state with $\ctwos = \qty{0.34(3)}{}$ and a $1/2^+$ excited state at $\ex = \qty{1.213(7)}{\MeV}$ carrying $\ctwos = \qty{0.77(9)}{}$. 
The resulting occupancies amount to \qty{4.7(5)}{} and \qty{1.7(2)}{} for the $0d_{5/2}$ and $1s_{1/2}$ orbitals, respectively; values consistent with the reduction factor $\text{R}_s$ presented above. Consequently, the valence ESPEs were firmly established in this experiment, and their values agree with both SFO-tls calculations within the uncertainty. The $\text{N}=14$ subshell closure amounts to \qty{2.8(2)}{\MeV} in \iso{20}{O}, which in \iso{22}{O} increases to \qty{4.1(1)} {\MeV} \cite{stanoiu2004}, making it a doubly magic nucleus. A previous \iso{19}{O}(d,p)\iso{20}{O} experiment to locate vacancies in \iso{19}{O} \cite{hoffman2012} also highlighted the predictive power of USD and USDA/B interactions in shell-model calculations to reproduce centroids of $0d_{5/2}$ and $1s_{1/2}$ orbitals.
\begin{table}[!htb]
\centering
\begin{tabular}{@{}cccc@{}}
\toprule
 \multicolumn{1}{c}{ESPE or gap / \unit{\MeV}} & Exp & SFO-tls & Mod1 \\ \midrule
 \multicolumn{1}{l}{$1s_{1/2}$} & -3.2(1) & -3.15(6) & -3.18(6) \\
 $\text{N}=14$ & 2.8(2) & 3.1(1) & 3.0(1) \\
 \multicolumn{1}{l}{$0d_{5/2}$} & -6.0(2) & -6.21(8) & -6.21(8) \\
 $\text{N} = 8$ & 8.3(5) & 9.93(8) & 8.04(8) \\
 \multicolumn{1}{l}{$0p_{1/2}$} & -14.2(5) & -16.14 & -14.25 \\
 $\text{N} = 6$ & 2.8(6) & 2.94 & 3.28 \\
 \multicolumn{1}{l}{$0p_{3/2}$} & -17.0(3) & -19.07 & -17.54 \\ \bottomrule
\end{tabular}
\caption{ESPEs and neutron energy gaps determined from the experimental data and from theoretical calculations using the SFO-tls and the Mod1 SFO-tls interactions.}
\label{tab:espes_gaps}
\end{table}

ESPEs for $0p$ orbitals are subject to more uncertainty. While the $0p_{1/2}$ ESPE is well constrained in the experimental data, the $0p_{3/2}$ ESPE is sensitive to missing-strength effects. Due to the limited \ex coverage ($\ex \leq \ex^{\text{IAS}}$) and \ctwos sensitivity ($\ctwos \geq \qty{0.04}{}$) of this experiment, this ESPE might shift towards more negative values if additional states are measured. This effect is qualitatively illustrated in \autoref{fig:espes} by the solid and dashed lines of theoretical $0p$ ESPEs, the latter representing the sum of theoretical calculations without the constraints mentioned\footnote{But limited by the maximum \ex range covered by our shell-model calculations of $\ex = \qty{20}{\MeV}$.}. The $0p_{3/2}$ orbital undergoes the largest shifts compared to the experimental conditions, with \qtyrange{3}{4}{\MeV} changes depending on the interaction. For the $0p_{1/2}$ orbits, the effect is less prominent, with $\sim \qty{1}{\MeV}$ shifts. As such, our calculated $0p_{3/2}$ ESPE and $\textrm{N} = 6$ gap are just lower limits.

The experimental ESPEs that delimit the $\text{N} = 8$ harmonic-oscillator gap agree with the tuned Mod1 interaction, whereas the original Hamiltonian overestimates them by \qty{2}{\MeV}, highlighting the need for a reduced $\textrm{N} = 8$ closure in the SM interaction to describe the present data. Along these lines, previous studies in \iso{20}{O} had also indicated the need for a reduced $p-sd$ gap. These include the increased B(E1) strength that required a \qty{1.31}{\MeV} smaller gap in the WB10 interaction \cite{tryggestad2003}, and the \qty{0.85}{\MeV} reduction needed to reproduce $1^-$ states populated in the \iso{10}{Be}(\iso{14}{C},$\alpha$) reaction when compared with the WBMB model \cite{wiedeking2005}, suggesting that these models still require fine-tuning to reproduce the experimental results. Neutron-transfer experiments offer a more direct way of constraining the $\text{N} = 8$ gap, which our results establish at \qty{8.3(5)}{\MeV} in \iso{20}{O}. In the doubly magic \iso{16}{O}, the gap amounts to \qty{6.6}{\MeV}, once the Wigner energy of self-conjugate nuclei is subtracted from the direct gap (\qty{11.5}{\MeV}) evaluated from the ground-state binding energies of \iso{15,16,17}{O} using the parametrisation of \cite{chasman2007}. Our value in \iso{20}{O} represents a \qty{26(8)}{\percent} increase relative to \iso{16}{O}.

Similar arguments apply to the $\text{N}=6$ spin-orbit gap. However, in this case, both theoretical $0p$ ESPEs shift in the same direction and roughly with the same magnitude, yielding a gap value that agrees with the experimental one (\qty{2.8(6)}{\MeV}) for both models. Relative to the doubly magic \iso{16}{O} nucleus, which presents a robust spin-orbit gap of \qty{6.2}{\MeV} \cite{purser1969} (\qty{6.9}{\MeV} in SFO-tls and \qty{6.6}{\MeV} in Mod1), our study sets a lower bound for the spin-orbit gap reduction at \qty{45.2(97)}{\percent}. 
\begin{table}[!htb]
\centering
\begin{tabular}{@{}cccc@{}}
\toprule
 & $0d_{5/2}-0d_{5/2}$ & $0d_{5/2}-0p_{1/2}$ & $0d_{5/2}-0p_{3/2}$ \\ \midrule
Central & -0.44 & -0.40 & -0.33 \\
Tensor & 0.09 & -0.22 & 0.11 \\
2b S.O. & -0.26 & -0.28 & -0.17 \\ \midrule
Total & -0.61 & -0.90 & -0.39 \\ \bottomrule
\end{tabular}
\caption{Spin-tensor decomposition of the neutron-neutron two-body monopole matrix elements in the original SFO-tls Hamiltonian. Recall that the Mod1 model applies a \qty{-0.125}{\MeV} correction to each total monopole.}
\label{tab:tbmes}
\end{table}

This reduction of the $\text{N} = 6$ from \iso{16}{O} to \iso{20}{O} is ascribed to the difference in magnitude of the two-body matrix elements that govern the ESPE evolution: $\text{V}^{\text{nn}}_{0d_{5/2},0p_{1/2}}$ and $\text{V}^{\text{nn}}_{0d_{5/2},0p_{3/2}}$. According to their values in \autoref{tab:tbmes}, the $0p_{1/2}$ ESPE decreases by a factor $\sim 2$  more rapidly than the $0p_{3/2}$ one, effectively narrowing the gap as four neutrons are added to the $0d_{5/2}$ orbital. The spin-tensor decomposition of the SFO-tls interaction suggests that the attractive tensor force between $0d_{5/2}-0p_{1/2}$ orbitals is the main factor determining the stronger $0p_{1/2}$ matrix element.

\section{Conclusions}
States up to an excitation energy of \qty{15}{\MeV} were populated in \iso{19}{O} by means of the one-neutron removal transfer reaction \iso{20}{O}(d,t), and their spin-parity assignments and spectroscopic factors were extracted by comparing with finite-range DWBA calculations. Subsequently, ESPEs for the $1s_{1/2}$, $0d_{5/2}$, $0p_{1/2}$, and $0p_{3/2}$ neutron orbitals were evaluated using previous measurements with the stripping \iso{20}{O}(d,p) reaction. After a comparison with state-of-the-art shell-model calculations using the SFO-tls interaction, more attractive neutron-neutron monopole matrix elements were required to attain a better reproduction of the experimental ESPEs, indicating that future developments are needed towards the goal of a universal interaction modelling shell structure in this region of the nuclear chart. This modified interaction succeeded in reproducing the experimental shell gaps, providing a full-strength determination of the $\text{N} = 8\;\text{and}\;14$ shell closures and only a lower limit of the spin-orbit $\text{N}=6$ gap due to a reduced (\qty{26(3)}{\percent}) $\nu0p_{3/2}$ measured strength. Our results support the need for a reduced $\textrm{N} = 8$ closure in \iso{20}{O} in shell-model calculations and underscore the role of the tensor force in diminishing the $\textrm{N} = 6$ gap for neutron-rich oxygen isotopes.



\section*{Acknowledgements}
M.L.G acknowledges financial support from the Xunta de Galicia (Spain) grant number ED481A-2022/419. J.L.F acknowledges financial support from Xunta de  Galicia (Spain) grant number ED481A-2020/069. I.B.C acknowledges financial support from the Xunta de Galicia (Spain) grant number ED481A-2025/051. This work was supported by the Spanish MINECO PID2024-160773NB-C21, Xunta de Galicia ED431C 2024/13, and the Maria de Maeztu Unit of Excellence CEX2023-001318-M funded by MICIU/AEI/10.13039/501100011033. The authors acknowledge the support provided by the technical staff of GANIL. This project has received funding from the European Union’s Horizon 2020 research and innovation programme under Grant Agreement No. 654002 (ENSAR2). The authors acknowledge the support of the ENSAR2 Transnational Access programme for providing access to GANIL. J. C. Z. thanks the Fundação de Amparo a Pesquisa do Estado de São Paulo (FAPESP) Grant No. 2018/04965-4. V. G. thanks the National Council for Scientific and Technological Development (CNPq) (Grant No. 304961/2017-5). G.F.G. acknowledges the support of the Natural Sciences and Engineering Research Council of Canada (NSERC).
\appendix
\section{Data availability}
Experimental data can be found in Reference \cite{e796_19_2022}.



\bibliography{biblio}






\end{document}